\documentclass[aps,prl,reprint,amsmath,amssymb,nofootinbib,nobibnotes]{revtex4-2}
\usepackage[T1]{fontenc}
\usepackage{lmodern,graphicx,tikz}
\newcommand{\Ec}{\mathcal E}
\newcommand{\Wb}{\mathcal W}
\newcommand{\dd}{\mathrm d}
\newcommand{\lead}[1]{\par\noindent\textit{#1.}---\ignorespaces}

\newcommand{\reg}{\mathrm{reg}}
\newcommand{\mreg}{M_{\reg}}
\newcommand{\ko}{\kappa_0}
\newcommand{\E}{\mathcal E_\kappa}
\begin{document}
\title{Positive Energy and the Maximum Entropy of AdS Black Holes}

\author{Peng-Xiang Hao$^{a}$}
\author{Zhe-fei Yu$^{b}$}
\email{yuzhefei@ucas.ac.cn}
\affiliation{$^a$Hetao Institute of Mathematics and Interdisciplinary Sciences, Futian Bonded Area, Shenzhen 518045, China}
\affiliation{$^b$Kavli Institute for Theoretical Sciences (KITS), University of Chinese Academy of Sciences, Beijing 100190, China}

\begin{abstract}
A black hole with scalar hair can maximize entropy at fixed mass yet never minimize free energy. We prove this in four-dimensional anti-de Sitter gravity with spherical symmetry. If regular, time-symmetric, untrapped centers have nonnegative energy, the classical equilibrium free energy equals that of pure gravity at every temperature. For a quadratic potential and fixed Robin boundary conditions we derive a sharp area bound including nonstatic exteriors. A linear calculation on the vacuum black hole of the same mass determines when hair increases the maximum entropy.
\end{abstract}
\maketitle

\lead{Introduction}
Which black hole has the largest horizon area at a given mass? In anti-de Sitter (AdS) gravity, the Penrose inequality usually bounds the area of a marginal surface by that of a Schwarzschild--AdS black hole of the same mass~\cite{penrose,hpen}. A scalar field outside the horizon, or \emph{scalar hair}, can change which solution sets the bound~\cite{folkprl,folk,en}.

Can we identify this solution from the equilibrium phase diagram? At the Hawking--Page transition the preferred state jumps from empty AdS to a large black hole~\cite{hp,witten}. The transition skips an entire range of smaller horizon areas.

We show that a neutral scalar can raise the maximum entropy over a mass interval while leaving the equilibrium free energy unchanged at every temperature. For a quadratic potential with a fixed Robin boundary condition, we can tell which black hole sets the sharp bound by solving a linear equation on the vacuum geometry of the prescribed mass.

\begin{figure}[t]
\centering
\begin{tikzpicture}[x=6.34cm,y=3.18cm,font=\footnotesize,black]
\begin{scope}[shift={(0,1.53)}]
\node[anchor=west,inner sep=0pt] at (0,1.113){\textbf{(a)}\quad Fixed temperature\quad $T=T_{\rm HP}$};
\foreach \y/\val in {0/0,.29411765/0.05,.5882353/0.10,.88235294/0.15}{
  \draw[black!15](0,\y)--(1,\y);
  \node[left] at (0,\y){$\val$};}
\foreach \x/\val in {0/0,.208333/0.25,.416667/0.5,.625/0.75,.833333/1}{
  \draw (\x,0)--(\x,-.019) node[below]{$\val$};}
\node[rotate=90] at (-.162,.5){$M-2b^2$};
\node[below] at (.5,-.112){Area $b^2$};
\fill[black!5] (0,0) -- plot coordinates {
(0.0000000,0.0000000) (0.0001562,0.0783567) (0.0006250,0.1523922) (0.0014062,0.2221971)
(0.0025000,0.2878622) (0.0039062,0.3494779) (0.0056250,0.4071350) (0.0076562,0.4609240)
(0.0100000,0.5109356) (0.0126562,0.5572594) (0.0156250,0.5999694) (0.0189062,0.6391502)
(0.0225000,0.6748936) (0.0264062,0.7072916) (0.0306250,0.7364364) (0.0351562,0.7624203)
(0.0400000,0.7853361) (0.0451562,0.8052763) (0.0506250,0.8223339) (0.0564062,0.8366019)
(0.0625000,0.8481734) (0.0689062,0.8571415) (0.0756250,0.8635992) (0.0826562,0.8676399)
(0.0900000,0.8693566) (0.0925926,0.8694268) (0.0976562,0.8688422) (0.1056250,0.8661899)
(0.1139062,0.8614923) (0.1225000,0.8548422) (0.1314063,0.8463320) (0.1406250,0.8360541)
(0.1501562,0.8241007) (0.1600000,0.8105635) (0.1701563,0.7955343) (0.1806250,0.7791045)
(0.1914062,0.7613653) (0.2025000,0.7424076) (0.2139062,0.7223220) (0.2256250,0.7011990)
(0.2376562,0.6791287) (0.2500000,0.6562009) (0.2626562,0.6325053) (0.2756250,0.6081311)
(0.2889062,0.5831676) (0.3025000,0.5577035) (0.3164062,0.5318275) (0.3306250,0.5056278)
(0.3451562,0.4791927) (0.3600000,0.4526099) (0.3751563,0.4259673) (0.3906250,0.3993522)
(0.4064063,0.3728518) (0.4225000,0.3465533) (0.4389062,0.3205435) (0.4556250,0.2949090)
(0.4726562,0.2697364) (0.4900000,0.2451119) (0.5076563,0.2211217) (0.5256250,0.1978518)
(0.5439062,0.1753881) (0.5625000,0.1538407) (0.5814063,0.1333185) (0.6006250,0.1139122)
(0.6201562,0.0957122) (0.6400000,0.0788092) (0.6601563,0.0632940) (0.6806250,0.0492569)
(0.7014062,0.0367888) (0.7225000,0.0259801) (0.7439062,0.0169216) (0.7656250,0.0097038)
(0.7876562,0.0044174) (0.8100000,0.0011529) (0.8326562,0.0000010) (0.8333333,0.0000000)
(0.8556250,0.0010523) (0.8789062,0.0043973) (0.9025000,0.0101269) (0.9264062,0.0183314)
(0.9506250,0.0291016) (0.9751562,0.0425281) (1.0000000,0.0587015)} --(1,0)--cycle;
\draw[black,line width=.88pt] plot coordinates {
(0.0000000,0.0000000) (0.0001562,0.0783567) (0.0006250,0.1523922) (0.0014062,0.2221971)
(0.0025000,0.2878622) (0.0039062,0.3494779) (0.0056250,0.4071350) (0.0076562,0.4609240)
(0.0100000,0.5109356) (0.0126562,0.5572594) (0.0156250,0.5999694) (0.0189062,0.6391502)
(0.0225000,0.6748936) (0.0264062,0.7072916) (0.0306250,0.7364364) (0.0351562,0.7624203)
(0.0400000,0.7853361) (0.0451562,0.8052763) (0.0506250,0.8223339) (0.0564062,0.8366019)
(0.0625000,0.8481734) (0.0689062,0.8571415) (0.0756250,0.8635992) (0.0826562,0.8676399)
(0.0900000,0.8693566) (0.0925926,0.8694268) (0.0976562,0.8688422) (0.1056250,0.8661899)
(0.1139062,0.8614923) (0.1225000,0.8548422) (0.1314063,0.8463320) (0.1406250,0.8360541)
(0.1501562,0.8241007) (0.1600000,0.8105635) (0.1701563,0.7955343) (0.1806250,0.7791045)
(0.1914062,0.7613653) (0.2025000,0.7424076) (0.2139062,0.7223220) (0.2256250,0.7011990)
(0.2376562,0.6791287) (0.2500000,0.6562009) (0.2626562,0.6325053) (0.2756250,0.6081311)
(0.2889062,0.5831676) (0.3025000,0.5577035) (0.3164062,0.5318275) (0.3306250,0.5056278)
(0.3451562,0.4791927) (0.3600000,0.4526099) (0.3751563,0.4259673) (0.3906250,0.3993522)
(0.4064063,0.3728518) (0.4225000,0.3465533) (0.4389062,0.3205435) (0.4556250,0.2949090)
(0.4726562,0.2697364) (0.4900000,0.2451119) (0.5076563,0.2211217) (0.5256250,0.1978518)
(0.5439062,0.1753881) (0.5625000,0.1538407) (0.5814063,0.1333185) (0.6006250,0.1139122)
(0.6201562,0.0957122) (0.6400000,0.0788092) (0.6601563,0.0632940) (0.6806250,0.0492569)
(0.7014062,0.0367888) (0.7225000,0.0259801) (0.7439062,0.0169216) (0.7656250,0.0097038)
(0.7876562,0.0044174) (0.8100000,0.0011529) (0.8326562,0.0000010) (0.8333333,0.0000000)
(0.8556250,0.0010523) (0.8789062,0.0043973) (0.9025000,0.0101269) (0.9264062,0.0183314)
(0.9506250,0.0291016) (0.9751562,0.0425281) (1.0000000,0.0587015)};
\draw[black] (0,1)--(0,0)--(1,0);
\draw[black,line width=1pt] (0,0)--(.83333,0);
\fill[black] (0,0) circle(2.2pt) (.833333,0) circle(2.2pt);
\draw[black,thin] (.021,.042)--(.094,.217);
\node[anchor=west,inner sep=1pt] at (.092,.238){AdS};
\node[anchor=west,inner sep=1pt] at (.61,.347){Schwarzschild--AdS};
\draw[black,thin] (.818,.296)--(.833,.042);
\draw[black,fill=white,line width=1pt] (.09259259,0.8694268) circle(2.6pt);
\draw[black] (.119,.879)--(.237,.942)--(.29,.942);
\node[black,anchor=west,inner sep=1pt] at (.297,.942){$b=1/3$};
\node[black,anchor=west,inner sep=1pt] at (.54,.719){Minimum at};
\node[black,anchor=west,inner sep=1pt] at (.54,.613){fixed area};
\draw[black] (.526,.69)--(.445,.69)--(.342,.5);
\end{scope}
\node[anchor=west,inner sep=0pt] at (0,1.113){\textbf{(b)}\quad Fixed mass\quad $M=M_0$};
\foreach \y/\val in {.095238/0.3696,.476190/0.3700,.857143/0.3704}{
  \draw[black!14] (0,\y)--(1,\y);
  \node[left] at (0,\y){$\val$};}
\foreach \x/\val in {0/0.1108,.444444/0.1110,.888889/0.1112}{
  \draw (\x,0)--(\x,-.019) node[below]{$\val$};}
\draw[black] (0,1)--(0,0)--(1,0);
\node[rotate=90] at (-.22,.5){Mass $M$};
\node[below] at (.5,-.114){Area $b^2$};
\begin{scope}
\clip (0,0) rectangle (1,1);
\draw[black!75,line width=.98pt,dash pattern=on 3pt off 1.6pt] plot coordinates {
(0.0000000,0.2361238) (0.0416667,0.2718624) (0.0833333,0.3075995) (0.1250000,0.3433350)
(0.1666667,0.3790691) (0.2083333,0.4148016) (0.2500000,0.4505327) (0.2916667,0.4862622)
(0.3074399,0.4997875) (0.3333333,0.5219902) (0.3750000,0.5577167) (0.4166667,0.5934417)
(0.4583333,0.6291651) (0.5000000,0.6648871) (0.5416667,0.7006076) (0.5833333,0.7363265)
(0.6250000,0.7720439) (0.6666667,0.8077599) (0.6913580,0.8289242) (0.7083333,0.8434743)
(0.7500000,0.8791872) (0.7916667,0.9148986) (0.8333333,0.9506085) (0.8750000,0.9863169)
(0.9166667,1.0220238) (0.9583333,1.0577292) (1.0000000,1.0934331)};
\draw[black,line width=.88pt] plot coordinates {
(0.0000000,-0.0920483) (0.0416667,-0.0563679) (0.0833333,-0.0206890) (0.1250000,0.0149884)
(0.1666667,0.0506642) (0.2083333,0.0863386) (0.2500000,0.1220115) (0.2916667,0.1576828)
(0.3074399,0.1711861) (0.3333333,0.1933527) (0.3750000,0.2290211) (0.4166667,0.2646879)
(0.4583333,0.3003533) (0.5000000,0.3360171) (0.5416667,0.3716795) (0.5833333,0.4073404)
(0.6250000,0.4429997) (0.6666667,0.4786576) (0.6913580,0.4997875) (0.7083333,0.5143140)
(0.7500000,0.5499688) (0.7916667,0.5856222) (0.8333333,0.6212741) (0.8750000,0.6569245)
(0.9166667,0.6925733) (0.9583333,0.7282207) (1.0000000,0.7638666)};
\draw[black,line width=.6pt] (0,0.4997875)--(1,0.4997875);
\draw[black!62,densely dotted] (0.3074399,0)--(0.3074399,0.4997875) (0.6913580,0)--(0.6913580,0.4997875);
\draw[black,<->,>=stealth,semithick] (0.3074399,.202)--(0.6913580,.202);
\end{scope}
\node[fill=white,inner sep=1pt] at (.5,.1){$+0.156\%$};
\draw[black!75,fill=white,line width=.88pt] (0.3074399,0.4997875) circle(2.25pt);
\fill[black] (0.6913580,0.4997875) circle(2.35pt);
\node[anchor=west,black!75,fill=white,inner sep=1pt] at (.018,.85){Schwarzschild--AdS};
\draw[black!75,thin] (.26,.786)--(.366,.56);
\node[anchor=east,black,fill=white,inner sep=1pt] at (.988,.327){Hairy};
\draw[black,thin] (.836,.37)--(.72,.493);
\node[anchor=east,fill=white,inner sep=1pt] at (.989,0.4997875){$M_0$};
\end{tikzpicture}
\caption{One hairy black hole, two comparisons ($\kappa=-5/8$). (a) At the Hawking--Page temperature, the curve gives the minimum free energy at each area. Only empty AdS and the vacuum hole at $b=1$ attain the global minimum. (b) At the mass $M_0$ of the marked hole ($b=1/3$), the hairy solution (solid) has a larger area than Schwarzschild--AdS (dashed). Equation~\eqref{eq:example} proves the sign of the gain. Its size is numerical.}
\label{fig:mass}
\end{figure}
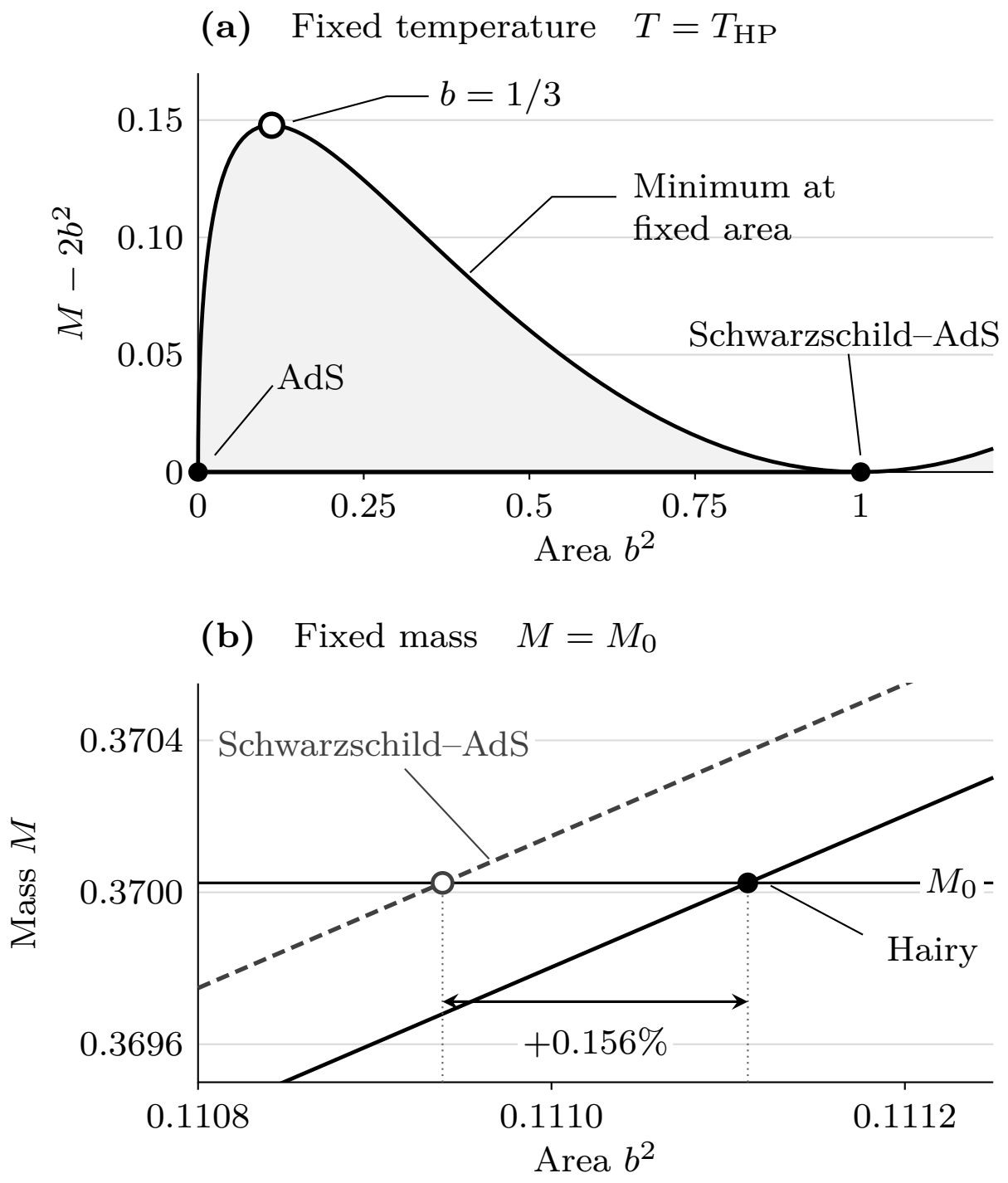

\lead{Two ways to compare black holes}
Let $A$ denote the area of a marginal sphere, $E$ the energy relative to empty AdS, $L$ the AdS radius, and $T$ the bath temperature. We use dimensionless variables
\begin{equation}\label{eq:units}
 b^2=\frac{A}{4\pi L^2},\qquad M=\frac{2G_NE}{L},\qquad t=4\pi LT .
\end{equation}
At fixed $T$, with $S=A/(4G_N)$, we minimize
\begin{equation}\label{eq:cost}
 \Phi_t=\frac{2G_N}{L}(E-TS)=M-\frac t2 b^2 .
\end{equation}
Both comparisons start with $\Ec(b)$, the infimum of the mass at fixed radius. At fixed $t$ we seek the lowest point of $\Ec(b)-tb^2/2$ [Fig.~\ref{fig:mass}(a)]. Matching the bath temperature alone does not guarantee a global minimum. At fixed $M$ we seek the largest attainable area, the rightmost intersection in Fig.~\ref{fig:mass}(b). In the Robin model we will prove that the infimum is attained and that $\Ec(b)$ grows strictly with radius.

Consider smooth spherical initial data with a round global AdS boundary (Sec.~S1~\cite{sm}). The inner sphere is future marginal with negative inward expansion, or a regular static throat. Outside it the spheres are untrapped and the areal radius $r$ increases. We compare only the exteriors. Extrinsic curvature and scalar momentum may be nonzero. We use $S$ as an area functional on general slices and as the entropy on static horizons. At $b=0$ we include smooth, time-symmetric, untrapped data with a regular center and $S=0$.

\lead{The scalar field and its energy}
We work in four dimensions with $L=1$ in the field equations. The bulk Lagrangian for a real scalar $\phi$ is proportional to $\mathcal R/2-(\nabla\phi)^2/2-V(\phi)$. We allow any smooth potential with $V=-3-\phi^2+O(\phi^4)$ near the vacuum. At infinity impose the mixed boundary condition
\begin{equation}\label{eq:tail}
 \phi=\frac{a}{r}+\frac{\beta}{r^2}+\cdots,\quad
 \beta=\Wb'(a),\quad \Wb(0)=0.
\end{equation}
Fix a smooth $\Wb$ with $\Wb'(0)=0$ to admit the vacuum. Write $F=(\nabla r)^2=1+r^2-\mu/r$. The slow falloff gives $\mu=-a^2r/2+\mu_0+o(1)$. The conserved mass includes the scalar contribution, $M=\mu_0+a\beta+\Wb(a)$ (Sec.~S1 and Refs.~\cite{am,en}). For $a\ne0$ the metric falls outside the asymptotically Schwarzschild--AdS class of Ref.~\cite{xy}.

\begingroup\interlinepenalty=10000
\noindent\textit{Theorem 1.} If every regular center in this class has nonnegative energy, then every admissible exterior satisfies
\begin{equation}\label{eq:bounds}
 \begin{aligned}
 M&\ge 2b^2 &&(b>0),\\
 M&\ge m(b)\equiv b+b^3 \qquad&&(b\ge1).
 \end{aligned}
\end{equation}
\endgroup
The first inequality is $E\ge T_{\rm HP}S$ with $T_{\rm HP}=1/(\pi L)$~\cite{gpp}. Only the vacuum black hole at $b=1$ saturates it. The second gives the exact minimum at every $b\ge1$, since $m(b)$ is the Schwarzschild--AdS mass.

For $0<b<1$, $\Phi_t>(4-t)b^2/2$. For $t\le4$, $\Phi_t$ exceeds zero, the value for empty AdS. At $t>4$ it exceeds $(4-t)/2$, the value for the vacuum hole at $b=1$. Thus no smaller hole ever minimizes $\Phi_t$.

For $b\ge1$ it remains to minimize $m(b)-tb^2/2$. At $t=4$ the vacuum hole at $b=1$ and empty AdS coexist. Above the transition the minimizing radius is $(t+\sqrt{t^2-12})/6$. The argument allows other zero-energy centers and requires no assumption about the outcome of collapse.

\lead{From a horizon to a regular center}
Where $V<-3$, the mass function $\mu$ can decrease outwards. We control this effect by constructing a regular center with the same weighted potential integral. Define
\[
 Y=rF,\quad p=r\phi',\quad
 w(r)=\exp\left[-\int_r^\infty \frac{p(s)^2}{2s}\,\dd s\right].
\]
Primes denote radial derivatives. With $n$ the future unit normal, the two gravitational constraints give
\begin{align}
 (wY)'&=w(1-r^2V-r^2\Xi),\qquad Y(b)=0,\label{eq:constraint}\\
 \Xi&=\tfrac12[n\phi-(nr)\phi']^2.\nonumber
\end{align}
Here $nf=n^\mu\nabla_\mu f$. The square vanishes on any radial slice of a static solution.

Place each scalar value at a new radius, $\widetilde\phi(\rho(r))=\phi(r)$, with $\rho(b)=0$ and vanishing momenta. To cancel $V$ shell by shell we need $\widetilde w\rho^2\dd\rho=wr^2\dd r$. The new weight itself depends on $\rho$. To solve for both, set $z=r/b$, $\omega(z)=w(bz)/b$ and
\[
 A_w(z)=3z^3\!\int_z^\infty \omega(u)\frac{\dd u}{u^4},\qquad x=A_w(1).
\]
The map $\rho=b[z^3-A_w(z)/x]^{1/3}$ preserves this weighted volume (Sec.~S2). In the integrated constraints the potential cancels, the curvature term gains a factor $(r/\rho)^2$, and $\Xi$ drops out. Hence $\widetilde w\widetilde Y\ge wY$ and the new center is untrapped. Its $O(\rho^3)$ scalar variation can be smoothed at vanishing mass cost.

At infinity $\rho-r=O(r^{-2})$ preserves $a$ and $\beta$, yet $\rho^3-r^3\to-b^2/x$. Retaining this finite shift and integrating by parts gives
\begin{align}
 \frac{M-\widetilde M}{b^2}
 &=x+\frac1x+\frac43\int_1^\infty (z-\rho/b)\,\dd A_w
     +\mathcal P,\label{eq:transport}\\
 \mathcal P&=b^{-2}\int_b^\infty wr^2\Xi\,\dd r\ge0 .\nonumber
\end{align}
Here $\widetilde M\ge0$ is the limiting mass of the smoothed centers. Since $A_w(z)$ averages a nondecreasing $\omega$, $\omega(z)\le A_w(z)\le1/b$ and $A_w'=3(A_w-\omega)/z\ge0$. Minimizing $x+1/x$ for $0<x\le1/b$ gives Eq.~\eqref{eq:bounds}. Equality forces constant $A_w$ and $\Xi=0$, hence a vacuum exterior.

\lead{The sharp area bound}
Theorem 1 leaves the minimum mass open for $0<b<1$, precisely the range skipped at the transition. We now take
\begin{equation}\label{eq:model}
 V=-3-\phi^2,\qquad \beta=\kappa a,\qquad \kappa\ge-2/\pi .
\end{equation}
The fixed Robin coupling $\kappa$ is bounded below by the center positivity threshold (Sec.~S3). For a vacuum hole of radius $b$, set $L_b=r^2[1+r^2-m(b)/r]$ and solve
\begin{equation}\label{eq:response}
 (L_bu_b')'=-2r^2u_b,\qquad
 u_b=\frac1r+\frac{\kappa_b}{r^2}+\cdots .
\end{equation}
Horizon regularity fixes the response $\kappa_b$. The mode obeys the Robin condition precisely at $\kappa=\kappa_b$. At a regular center $u_0=2\arctan(r)/(\pi r)$ gives $\kappa_0=-2/\pi$.

\noindent\textit{Theorem 2.} In the theory~\eqref{eq:model}, regular centers have nonnegative energy. The minimum mass $\Ec_\kappa(b)$ increases strictly from zero to infinity. At each $b>0$ a static exterior attains it, uniquely up to slicing and scalar reflection. It is Schwarzschild--AdS for $\kappa\ge\kappa_b$ and has hair for $\kappa<\kappa_b$. Hence for $M>0$,
\begin{equation}\label{eq:max}
 S_{\max}(M)=\frac{\pi L^2}{G_N}
                   \big[\Ec_\kappa^{-1}(M)\big]^2.
\end{equation}
To identify the maximizing branch, solve $m(b_{\rm v})=M$ for the \emph{vacuum} radius. With $S_{\rm vac}=\pi L^2b_{\rm v}^2/G_N$, we find
\begin{equation}\label{eq:test}
 S_{\max}(M)>S_{\rm vac}(M)
 \quad\Longleftrightarrow\quad \kappa<\kappa_{b_{\rm v}} .
\end{equation}
If hair lowers the mass at $b_{\rm v}$, the strictly increasing curve $\Ec_\kappa$ reaches $M$ at a larger radius. Otherwise it reaches $M$ at $b_{\rm v}$. This test requires no monotonicity of $\kappa_b$ in $b$. Computing the size of the gain requires the nonlinear solution.

\begin{figure}[t]
\centering
\begin{tikzpicture}[x=6.52cm,y=4.32cm,font=\footnotesize,black]
\begin{scope}
\clip (0,0.3596958) rectangle (1,1);
\fill[fill=black!9] (0,0.3596958)--plot coordinates {
(0.0000000,0.3596958) (0.0100000,0.3743247) (0.0200000,0.3890597) (0.0300000,0.4038878)
(0.0400000,0.4187952) (0.0500000,0.4337673) (0.0600000,0.4487888) (0.0700000,0.4638439)
(0.0800000,0.4789157) (0.0900000,0.4939869) (0.1000000,0.5090394) (0.1100000,0.5240546)
(0.1200000,0.5390132) (0.1300000,0.5538955) (0.1400000,0.5686811) (0.1500000,0.5833494)
(0.1600000,0.5978795) (0.1700000,0.6122501) (0.1800000,0.6264398) (0.1900000,0.6404269)
(0.2000000,0.6541898) (0.2100000,0.6677069) (0.2200000,0.6809567) (0.2300000,0.6939178)
(0.2400000,0.7065691) (0.2500000,0.7188898) (0.2600000,0.7308594) (0.2700000,0.7424578)
(0.2800000,0.7536657) (0.2900000,0.7644640) (0.3000000,0.7748342) (0.3100000,0.7847586)
(0.3200000,0.7942202) (0.3300000,0.8032025) (0.3333333,0.8060873) (0.3400000,0.8116898)
(0.3500000,0.8196674) (0.3600000,0.8271210) (0.3700000,0.8340375) (0.3800000,0.8404042)
(0.3900000,0.8462096) (0.4000000,0.8514427) (0.4100000,0.8560936) (0.4200000,0.8601530)
(0.4300000,0.8636125) (0.4400000,0.8664645) (0.4500000,0.8687023) (0.4600000,0.8703196)
(0.4700000,0.8713113) (0.4800000,0.8716728) (0.4900000,0.8714002) (0.5000000,0.8704904)
(0.5100000,0.8689408) (0.5200000,0.8667496) (0.5300000,0.8639156) (0.5400000,0.8604381)
(0.5500000,0.8563170) (0.5600000,0.8515529) (0.5700000,0.8461465) (0.5800000,0.8400995)
(0.5900000,0.8334136) (0.6000000,0.8260913) (0.6100000,0.8181353) (0.6200000,0.8095486)
(0.6300000,0.8003349) (0.6400000,0.7904978) (0.6500000,0.7800416) (0.6600000,0.7689706)
(0.6700000,0.7572896) (0.6800000,0.7450034) (0.6900000,0.7321172) (0.7000000,0.7186363)
(0.7100000,0.7045664) (0.7200000,0.6899131) (0.7300000,0.6746823) (0.7400000,0.6588800)
(0.7500000,0.6425124) (0.7600000,0.6255855) (0.7700000,0.6081059) (0.7800000,0.5900799)
(0.7900000,0.5715140) (0.8000000,0.5524147) (0.8100000,0.5327885) (0.8200000,0.5126422)
(0.8300000,0.4919823) (0.8400000,0.4708156) (0.8500000,0.4491486) (0.8600000,0.4269880)
(0.8700000,0.4043405) (0.8800000,0.3812128) (0.8900000,0.3576114) (0.9000000,0.3335431)
(0.9100000,0.3090142) (0.9200000,0.2840314) (0.9300000,0.2586012) (0.9400000,0.2327300)
(0.9500000,0.2064243) (0.9600000,0.1796903) (0.9700000,0.1525343) (0.9800000,0.1249626)
(0.9900000,0.0969814) (1.0000000,0.0685968)}--(1,0.3596958)--cycle;
\end{scope}
\foreach \y/\val in {0/-0.66,.30769231/-0.64,.61538462/-0.62,.92307692/-0.60}{
  \draw[black!13](0,\y)--(1,\y);
  \node[left] at (0,\y){$\val$};}
\draw (0,1)--(0,0)--(1,0);
\foreach \x in {0,0.2,0.4,0.6,0.8,1}{
  \draw (\x,0)--(\x,-.018) node[below]{$\x$};}
\node[anchor=west,inner sep=0pt] at (0,1.047){Robin coupling $\kappa$};
\node[below] at (.5,-.09){Horizon radius $b$};
\draw[black,dashed] (0,0.3596958)--(1,0.3596958);
\draw[black,line width=.88pt] plot coordinates {
(0.0000000,0.3596958) (0.0100000,0.3743247) (0.0200000,0.3890597) (0.0300000,0.4038878)
(0.0400000,0.4187952) (0.0500000,0.4337673) (0.0600000,0.4487888) (0.0700000,0.4638439)
(0.0800000,0.4789157) (0.0900000,0.4939869) (0.1000000,0.5090394) (0.1100000,0.5240546)
(0.1200000,0.5390132) (0.1300000,0.5538955) (0.1400000,0.5686811) (0.1500000,0.5833494)
(0.1600000,0.5978795) (0.1700000,0.6122501) (0.1800000,0.6264398) (0.1900000,0.6404269)
(0.2000000,0.6541898) (0.2100000,0.6677069) (0.2200000,0.6809567) (0.2300000,0.6939178)
(0.2400000,0.7065691) (0.2500000,0.7188898) (0.2600000,0.7308594) (0.2700000,0.7424578)
(0.2800000,0.7536657) (0.2900000,0.7644640) (0.3000000,0.7748342) (0.3100000,0.7847586)
(0.3200000,0.7942202) (0.3300000,0.8032025) (0.3333333,0.8060873) (0.3400000,0.8116898)
(0.3500000,0.8196674) (0.3600000,0.8271210) (0.3700000,0.8340375) (0.3800000,0.8404042)
(0.3900000,0.8462096) (0.4000000,0.8514427) (0.4100000,0.8560936) (0.4200000,0.8601530)
(0.4300000,0.8636125) (0.4400000,0.8664645) (0.4500000,0.8687023) (0.4600000,0.8703196)
(0.4700000,0.8713113) (0.4800000,0.8716728) (0.4900000,0.8714002) (0.5000000,0.8704904)
(0.5100000,0.8689408) (0.5200000,0.8667496) (0.5300000,0.8639156) (0.5400000,0.8604381)
(0.5500000,0.8563170) (0.5600000,0.8515529) (0.5700000,0.8461465) (0.5800000,0.8400995)
(0.5900000,0.8334136) (0.6000000,0.8260913) (0.6100000,0.8181353) (0.6200000,0.8095486)
(0.6300000,0.8003349) (0.6400000,0.7904978) (0.6500000,0.7800416) (0.6600000,0.7689706)
(0.6700000,0.7572896) (0.6800000,0.7450034) (0.6900000,0.7321172) (0.7000000,0.7186363)
(0.7100000,0.7045664) (0.7200000,0.6899131) (0.7300000,0.6746823) (0.7400000,0.6588800)
(0.7500000,0.6425124) (0.7600000,0.6255855) (0.7700000,0.6081059) (0.7800000,0.5900799)
(0.7900000,0.5715140) (0.8000000,0.5524147) (0.8100000,0.5327885) (0.8200000,0.5126422)
(0.8300000,0.4919823) (0.8400000,0.4708156) (0.8500000,0.4491486) (0.8600000,0.4269880)
(0.8700000,0.4043405) (0.8800000,0.3812128) (0.8900000,0.3576114) (0.9000000,0.3335431)
(0.9100000,0.3090142) (0.9200000,0.2840314) (0.9300000,0.2586012) (0.9400000,0.2327300)
(0.9500000,0.2064243) (0.9600000,0.1796903) (0.9700000,0.1525343) (0.9800000,0.1249626)
(0.9900000,0.0969814) (1.0000000,0.0685968)};
\draw[black!75,line width=.85pt,dash pattern=on 4pt off 1.4pt on 1pt off 1.4pt] (0,0.5384615)--(1,0.5384615);
\draw[black,densely dotted] (.333333,0)--(.333333,0.8060873);
\fill[black] (.333333,0.8060873) circle(1.9pt);
\draw[black,fill=white] (.333333,0.5384615) circle(2pt);
\node[black!75,fill=white,inner sep=.8pt] at (.932,.61){$-5/8$};
\node at (.536,.67){Hairy};
\node[black] at (.728,.882){$\kappa_b$};
\node[black] at (.575,.255){$\kappa_0=-2/\pi$};
\node[black,anchor=east] at (.33,.215){$b=1/3$};
\end{tikzpicture}
\caption{Vacuum response $\kappa_b$ (solid). At fixed radius $b$, a hairy hole minimizes the mass in the shaded region $\kappa_0\le\kappa<\kappa_b$. At fixed mass $M$, read the plot at $b=b_{\rm v}(M)$ to test for an entropy gain. The open and filled circles mark $-5/8$ and $\kappa_{1/3}$.}
\label{fig:response}
\end{figure}
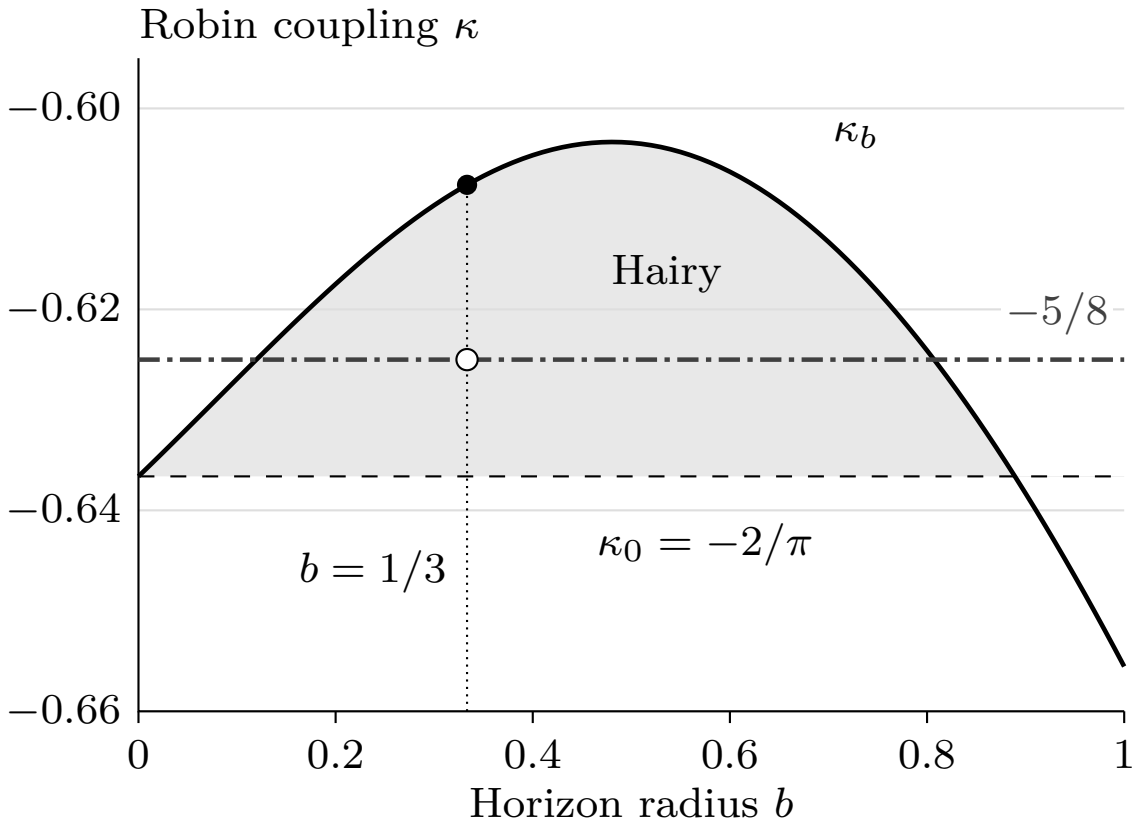

Why should a linear test suffice? Earlier work studied hairy black holes and Robin solitons~\cite{hm,bizon} and related the regular mode to stability~\cite{hw,ficek}. Harada \emph{et al.}~\cite{harada} found the neutral onset curve in Fig.~\ref{fig:response} ($\kappa=\cot\zeta$) and compared thermal phases numerically. Their entropy comparison at fixed mass and charge concerned charged holes. A zero mode alone cannot exclude a lower mass on a disconnected branch or on nonstatic data.

\lead{Vacuum optimality}
The regular mode $u_b$ is positive and decreasing. For $F_b=L_b/r^2$, $y=ru_b$ obeys $(F_by')'=m(b)y/r^3$. A positive horizon value precludes a first zero, and Eq.~\eqref{eq:response} then gives $u_b'<0$.

Set $j=L_b u_b'/u_b$ and $D_2=\mu-m(b)-j\phi^2/2$. The mode lets us complete a square in Eq.~\eqref{eq:constraint},
\begin{align}
 \frac{(wD_2)'}w
 &=\frac{L_b}{2}\left(\phi'-\frac{u_b'}{u_b}\phi\right)^2
   -\frac{rj}{4}\phi^2\phi'^2+r^2\Xi .\label{eq:square}
\end{align}
Since $j<0$, all three terms are nonnegative. Integrating from the inner boundary, where $D_2=0$, gives
\begin{equation}\label{eq:linear}
 M\ge m(b)+\tfrac12(\kappa-\kappa_b)a^2 .
\end{equation}

At $b=0$ this proves the premise of Theorem 1. At $b>0$ it proves vacuum optimality for $\kappa\ge\kappa_b$, even at threshold by the second term in Eq.~\eqref{eq:square}. For $\kappa<\kappa_b$ the bound drops below $m(b)$. Can a physical solution do so?

\lead{Comparison with static solutions}
First bound $M$ at fixed $b,a$, then minimize over $a$. We relax $\beta=\kappa a$ only for an auxiliary static family labeled by the horizon value $c=\phi(b)$. At fixed $b>0$, varying $c$ covers each field value at any given $r$ exactly once. The same holds for $a$, as proved below.

Write $\beta_s(b,a)$ for the static response and $I(b,a)=\mu_{0,s}+a\beta_s$. Static variations at fixed $r$ obey $[w(\delta Y+Yp\,\delta\phi)]'=0$. Evaluating at both ends gives
\begin{equation}\label{eq:variations}
 I_a=-\beta_s,\qquad I_b=b\,t_H,\qquad t_H=4\pi LT_H ,
\end{equation}
where $T_H$ is the hole's Hawking temperature.

At each $r$ match the trial field to the static solution with the same local $\phi$. This cancels $V$ in the two constraints. The selected solution can vary with $r$, so its slope $p_*$ can differ from $p$. Denote its $Y$ by $\widehat Y$. At fixed $b$ the conserved variation vanishes at the horizon, giving $\partial_\phi\widehat Y=-\widehat Yp_*$. The chain rule along the trial profile yields
\begin{equation}\label{eq:sharp}
 \frac{\dd[w(\widehat Y-Y)]}{\dd\log r}
 =w\left[\frac{\widehat Y}{2}(p-p_*)^2+r^3\Xi\right]\ge0 .
\end{equation}
The difference vanishes at the horizon. Let $a_r$ denote the amplitude of the static solution selected at $r$. Matching the tails gives $a_r-a=(\beta-\beta_s)/r+o(r^{-1})$. In $Y$ the term $r(a_r^2-a^2)/2$ therefore tends to $a(\beta-\beta_s)$. Thus $\widehat Y-Y\to\mu_0+a\beta-I(b,a)$. Adding the Robin boundary term gives
\begin{equation}\label{eq:objective}
 M\ge I(b,a)+\kappa a^2/2 .
\end{equation}
By Eq.~\eqref{eq:variations}, $I(b,a)=m(b)-\int_0^a\beta_s(b,\alpha)\,\dd\alpha$. Thus the right side of Eq.~\eqref{eq:objective} is the fixed-area effective potential~\cite{hh,bat}. Its extrema give static masses. Equation~\eqref{eq:sharp} makes it a lower bound for \emph{every} admissible exterior with the same $b,a$. Equality requires $p=p_*$, fixing one static profile, and $\Xi=0$, allowing radial slices of that spacetime (Sec.~S5).

\lead{Why the matching is unique}
Take $c>0$ and set $K=-p/\phi$, $D=3+r^{-2}+\phi^2$. Integrating the static scalar equation $(wr^2F\phi')'=-2wr^2\phi$ and the constraint gives
\[
 K(r)=\frac{2\int_b^r w(s)s^2\phi(s)\,\dd s}
 {\phi(r)\int_b^r w(s)s^2 D(s)\,\dd s}.
\]
As long as $K<1$, $r\phi$ increases. Using $s\phi(s)\le r\phi(r)$ in the numerator yields $K<1$ and $DK\le3$ (Sec.~S4). Thus $K$ cannot reach one and $r\phi\ge bc$. To show that two profiles cannot cross, vary $c$. The variation $\xi=\partial_c\phi$ obeys
\[
 \frac{\dd}{\dd\log r}\big[wY(\phi\,r\xi'-p\xi)\big]
  =wr^3\xi\phi^3 K(4-DK).
\]
The bracket starts at zero and grows while $\xi>0$. Hence $\xi/\phi$ increases from $1/c$, precluding a first zero of $\xi$. Thus $\xi\ge\phi/c$ and $a_c\equiv\partial_c a\ge a/c\ge b$. Both $\phi(r)$ and $a$ increase with $c$ and cover the real line by reflection.

The same identity controls the response ratio $R_b(a)=\beta_s(b,a)/a$. At infinity the bracket equals $-a^2a_c R_b'(a)>0$. Thus $R_b$ decreases strictly from $\kappa_b$ as $a$ increases from zero.

\lead{Restoring the Robin condition}
For $z=|\phi|$, set $Z=1+z^2/2-z^3/[100(1+z)]$. Since $2Z(3Z+V)\ge Z_\phi^2$, completing a square makes $w[\mu+r^3(Z-1)]$ nondecreasing. Hence $I\ge |a|^3/100$ (Sec.~S5). This dominates the Robin term at large $|a|$, ensuring a finite minimum.

The effective potential has derivative $a[\kappa-R_b(a)]$. For $\kappa\ge\kappa_b$ its minimum is at zero. Otherwise the potential initially decreases, and strict decrease of $R_b$ gives exactly one positive minimizer and its reflection. The vacuum then has higher mass. In either case stationarity imposes $\beta_s=\kappa a$, so a physical solution attains the bound,
\begin{equation}\label{eq:envelope}
 \Ec_\kappa(b)=\min_{a\in\mathbb R}
                 \left[I(b,a)+\frac{\kappa a^2}{2}\right].
\end{equation}
The cubic bound and uniqueness for $a\ge0$ imply continuity of the minimizer. At two nearby radii use each minimizer as a trial at the other (Sec.~S5). Both bounds on the difference quotient tend to $I_b$, giving $\Ec_\kappa'(b)=b\,t_H>0$ even at onset. Since $2b^2\le\Ec_\kappa(b)\le m(b)$, the inverse exists for every $M>0$.

\lead{An interval of greater entropy}
Fix $\kappa=-5/8$. Inserting the regular center mode $u_0$ into the quadratic form associated with Eq.~\eqref{eq:response} gives the analytic bound (Sec.~S3)
\begin{equation}\label{eq:witness}
 \kappa_b\ge\kappa_0-\frac{8b^3}{3\pi^2}
   +m(b)\left(\frac12-\frac4{\pi^2}-\frac{4b^4}{9\pi^2}\right).
\end{equation}
The right side is concave for $b>0$ and exceeds $-5/8$ at $1/6$ and $3/5$, hence also in between. Since $m(1/6)<1/5$ and $m(3/5)>4/5$, the vacuum radius lies in this range whenever $1/5\le M\le4/5$. Equation~\eqref{eq:test} therefore gives
\[
 S_{\max}(M)>S_{\rm vac}(M)
 \qquad \left(\frac15\le M\le\frac45\right).
\]
These endpoints need not be the transition masses (Sec.~S6).

For Fig.~\ref{fig:mass} we start from the hairy hole of radius $b=1/3$. Theorems 1 and 2 bound its mass by
\begin{equation}\label{eq:example}
 \frac29<M_0\equiv\Ec_{-5/8}(1/3)<\frac{10}{27}.
\end{equation}
Here $10/27$ is the vacuum mass at the same \emph{area}. At the same \emph{mass} $M_0$, the vacuum hole therefore has a smaller radius. Numerically $M_0\simeq0.370025$ and the entropy gain is $0.156\%$ (Sec.~S7). The hairy hole has $t_H\simeq3.9935$, while the bath in Fig.~\ref{fig:mass}(a) has $t=4$.

\lead{Scope of the bound}
The negative Robin coupling introduces a scale~\cite{fhr}, unlike the conformally invariant conditions in Ref.~\cite{folk}. For any finite $s$, $\Wb(a)+s|a|^3/3=\kappa a^2/2+s|a|^3/3$ is negative near $a=0$ for $a\ne0$. Hence the sufficient condition in Eq.~(3.125) of Ref.~\cite{en} for a vacuum bound leaves this case open. Our interval realizes the hairy reference envisaged in their Eq.~(3.124).

\smallskip
\lead{Conclusion}
A black hole with scalar hair can have the largest area at its mass yet never minimize the free energy. The Hawking--Page transition skips the areas where hair can lower the mass. Thus even the full temperature dependence of the equilibrium free energy leaves the sharp area bound undetermined. In the quadratic Robin theory a linear test on the vacuum hole of the same mass identifies the maximizing branch. Whether the bound holds beyond spherical symmetry remains open.

\smallskip

\lead{Acknowledgments}
Z.Y. is supported by
 funds from the UCAS program of Special Research Assistant, and partly supported by NSFC Grant
No. 12175237.

\smallskip

\noindent\textit{AI Use Disclosure.} OpenAI ChatGPT and Codex (\mbox{GPT-6}) assisted with literature review, code, figures and writing.

\onecolumngrid
\clearpage
\setcounter{section}{0}
\setcounter{secnumdepth}{1}
\setcounter{equation}{0}
\setcounter{figure}{0}
\setcounter{table}{0}
\renewcommand{\theequation}{S\arabic{equation}}
\renewcommand{\thesection}{S\arabic{section}}
\renewcommand{\thefigure}{S\arabic{figure}}
\renewcommand{\thetable}{S\arabic{table}}
\allowdisplaybreaks[1]
\begin{center}
  \large\bfseries Supplemental Material for\\
  Positive Energy and the Maximum Entropy of AdS Black Holes
\end{center}

\setcounter{page}{1}
\renewcommand{\thepage}{S\arabic{page}}
\medskip
\noindent
Sections S1 and S2 derive the free-energy bound (Theorem 1). Sections S3--S5 determine the minimum mass at a given area and invert it to find the maximum area at fixed mass (Theorem 2). Section S6 proves the strict entropy gain, and Sec.~S7 gives numerical checks. Reference numbers refer to the Letter.

\section{Spherical data and the energy at infinity}\label{sm:sec:data}

We set $L=1$ in the field equations. Up to the gravitational prefactor, the four-dimensional Lagrangian is $\mathcal R/2-(\nabla\phi)^2/2-V(\phi)$ for a real neutral scalar. In Secs.~\ref{sm:sec:data} and \ref{sm:sec:transport} we allow smooth potentials with $V=-3-\phi^2+O(\phi^4)$ near the vacuum and smooth mixed boundary conditions. Sections~\ref{sm:sec:linear}--\ref{sm:sec:checks} specialize to a quadratic potential and a fixed Robin coupling.

Write $M=2G_NE/L$, $b=r_H/L$, and $t=4\pi LT$. The quantity to minimize at fixed $t$ is $\Phi_t=2G_N(E-TS)/L=M-tb^2/2$. We use $S=\pi L^2 b^2/G_N$ for the entropy of a static horizon and the same area functional for a marginal sphere on a general slice.

\paragraph{Admissible data.}
Let $n$ be the future unit normal to a spherical slice and $s$ the outward unit normal to a round sphere within it. Write $nf=n^\mu\nabla_\mu f$ and similarly for $s$. For the areal radius $r$ and the scalar $\phi$, put
\[
 P=sr,\qquad v=nr,\qquad \pi_\phi=n\phi,\qquad
 F=P^2-v^2=1+r^2-\frac{\mu}{r},\qquad Y=rF .
\]
Here $P$ measures the change in radius per unit proper distance along the slice. The null expansions along $n\pm s$ are $2(v\pm P)/r$. At $r=b$ we allow a future marginal sphere with $P=-v>0$ or a regular static throat with $P=v=0$. We require $P>|v|$ for $r>b$. Thus $Y(b)=0$ and $Y>0$ outside. The data are smooth in proper distance, with $F,\phi,\pi_\phi,v$ smooth in areal radius up to $b$. At the round global AdS end we use the orthogonal frame with differentiated decay $v=O(r^{-1/2-\epsilon})$, $\epsilon>0$.

At $b=0$ compare smooth, time-symmetric, untrapped centers. The extrinsic curvature and $\pi_\phi$ vanish, $F=1+O(r^2)$ at the origin, and $F>0$ throughout. These data have zero horizon area. Their mass infimum $\mreg$ satisfies $\mreg\le0$ because empty AdS belongs to the class.

\paragraph{Constraint.}
Primes denote radial derivatives and dots denote $\dd/\dd\log r$. With intrinsic metric $g=P^{-2}\dd r^2+r^2\dd\Omega_2^2$, extrinsic curvature $\mathsf K=\mathcal L_n g/2$, and gravitational coupling absorbed into $\phi$, the constraints read
\[
 \mathcal R_g=|\nabla\phi|_g^2+2V+\pi_\phi^2+|\mathsf K|_g^2-(\operatorname{tr}_g \mathsf K)^2,\qquad
 \operatorname{div}_g(\mathsf K-(\operatorname{tr}_g \mathsf K)g)=\pi_\phi\,\dd\phi .
\]
The angular eigenvalue of $\mathsf K$ is $v/r$. The momentum constraint then fixes its radial eigenvalue to $v'+r\pi_\phi\phi'/2$. Substituting both and $\mathcal R_g=2[1-(rP^2)']/r^2$ into the Hamiltonian constraint eliminates $v'$. Define
\[
 p=r\phi',\qquad h=p^2/2,\qquad
 \Xi=(\pi_\phi-v\phi')^2/2,\qquad
 w(r)=\exp\left[-\int_r^\infty h(s)\frac{\dd s}{s}\right].
\]
The square $\Xi$ removes the change in $\phi$ due to radial motion of the slice. We require $\int_b^\infty r^2\Xi\,\dd r<\infty$. The mass equation and its integrating-factor form are
\begin{equation}\label{sm:eq:constraint}
 \mu'=r^2(V+3+\Xi)+h F,\qquad
 (wY)'=w(1-r^2V-r^2\Xi),\qquad Y(b)=0 .
\end{equation}
In a static spacetime we require the scalar to share the spacetime symmetries. Then $\Xi=0$ on any radial slice. In static coordinates the metric is $-w^2F\,\dd\tau^2+\dd r^2/F+r^2\dd\Omega_2^2$. With time normalized at infinity the Hawking temperature satisfies $t_H=4\pi LT_H=w(b)F'(b)$.

\paragraph{From the asymptotic coefficients to the energy.}
Use differentiated falloff $\phi=a/r+\beta/r^2+O(r^{-2-\epsilon})$ with $\beta=\Wb'(a)$ and $\Wb(0)=\Wb'(0)=0$. For Robin data $\Wb(a)=\kappa a^2/2$. The $r^{-3}$ terms in $V+3+h$ cancel. More explicitly $(w\mu)'=w[r^2(V+3+h+\Xi)+h]$, where $w=1+O(r^{-2})$ and $r^2(V+3+h)=-a^2/2+O(r^{-1-\epsilon})$ after decreasing $\epsilon$ to at most one. Integrating Eq.~\eqref{sm:eq:constraint} with its weight gives
\begin{equation}\label{sm:eq:charge}
 \mu=-a^2r/2+\mu_0+o(1),\qquad M=\mu_0+a\beta+\Wb(a).
\end{equation}
The finite metric coefficient $\mu_0$ alone does not give the energy. Choose a time translation with lapse $N/P\to1$ and vanishing shift near infinity. In areal gauge the radial derivative terms of the smeared Hamiltonian constraint are $(N/P)[(rP^2)'+r^2P^2\phi'^2/2]$ in our mass units. The surface variation that cancels their boundary term is
\[
 \lim_{r\to\infty}\frac{N}{P}
  \left[\delta(\mu-rv^2)-r^2P^2\phi'\delta\phi\right]
  =\delta\mu_0+a\,\delta\beta+2\beta\,\delta a .
\]
Indeed, $P^2=F+v^2$ and $rv^2=o(1)$, with the same falloff for variations. The scalar term cancels the linear divergence in $\delta\mu$. Holding the function $\Wb$ fixed gives $\delta\Wb=\beta\,\delta a$, so the finite expression integrates to Eq.~\eqref{sm:eq:charge}, normalized to zero on AdS~\cite{am,en}.

For nonstatic data $\Phi_t$ serves as a comparison functional. A black hole attaining the equilibrium minimum is static and has $T_H=T$. The argument assumes no equilibration under evolution and includes no radiation correction.

\section{The free-energy bound}\label{sm:sec:transport}

We first keep the center mass infimum $\mreg$ finite and arbitrary. The idea is to move the inner sphere to the center while retaining the scalar value on each shell. Preserving the weighted volume $wr^2\dd r$ in Eq.~\eqref{sm:eq:constraint} then cancels the entire potential contribution. This avoids any pointwise sign assumption on $V+3$.

\paragraph{How the radial map is fixed.}
Let $\widetilde\phi(\rho(r))=\phi(r)$, $\widetilde v=\widetilde\pi_\phi=0$. Write $z=r/b$, $\sigma=\rho/b$, $u=\sigma/z$, $\omega(z)=w(bz)/b$, and $\mathcal J=\dd(\rho^3)/\dd(r^3)$. Primes in this construction denote $z$ derivatives. We seek $u(1)=0$ and $u(\infty)=1$. The volume condition requires $\widetilde w=w/\mathcal J$. Since $\dd\log r/\dd\log\rho=u^3/\mathcal J$, we have $\widetilde h=h(u^3/\mathcal J)^2$. Taking the logarithmic derivative of the weight condition therefore gives
\[
 \mathcal J'=(\omega'/\omega)(\mathcal J-u^3),\qquad (u^3)'=3(\mathcal J-u^3)/z .
\]
Thus $z^3(\mathcal J-u^3)/\omega$ is constant. Integrating the second equation with the two endpoint values fixes this constant to $1/x$, where
\[
 A_w(z)=3z^3\int_z^\infty\omega(v)\frac{\dd v}{v^4},\qquad x=A_w(1),\qquad \sigma^3=z^3-A_w(z)/x .
\]
The average $A_w$ lies between $\omega(z)$ and $1/b$, with $A_w'=3(A_w-\omega)/z\ge0$. The resulting map satisfies
\[
 \mathcal J=\frac{\dd(\rho^3)}{\dd(r^3)}
   =u^3+\frac{\omega}{xz^3}>0,\qquad
  \mathcal J'=\frac{\omega'}{xz^3},\qquad
  u'=\frac{\omega}{xz^4u^2}.
\]
Conversely, these identities give $\dd\log(w/\mathcal J)/\dd\log\rho=\widetilde h$. Both $w$ and $\mathcal J$ tend to one. Hence $\widetilde w=w/\mathcal J$ has the required normalization and $\widetilde w\rho^2\dd\rho=wr^2\dd r$. Subtracting the integrated constraints with $\widetilde Y(0)=Y(b)=0$ gives
\begin{equation}\label{sm:eq:transportdiff}
 \widetilde w\widetilde Y(\rho(r))-wY(r)=
 \int_b^r w(s)\big[u(s/b)^{-2}-1+s^2\Xi(s)\big]\,\dd s .
\end{equation}
The factor $u^{-2}$ comes from $\dd\rho/\dd r=\mathcal J/u^2$. Since $0<u<1$ outside the inner endpoint, the right side is nonnegative and the new center is untrapped. The singularity is integrable because $\mathcal J(1)>0$ implies $\rho\propto(r-b)^{1/3}$ to leading order.

\paragraph{Smoothing the center and comparing the asymptotic ends.}
Near zero, $\widetilde\phi=\phi(b)+O(\rho^3)$ with derivative $O(\rho^2)$. To ensure smoothness on a ball, freeze the scalar at $\phi(b)$ for $\rho<\delta$ and interpolate with a smooth cutoff by $2\delta$. The derivative there is $O(\delta^2)$. Outside the interpolation the weight is unchanged and the change of $\widetilde w\widetilde Y$ is a constant $O(\delta)$. On a fixed small ball $1-\rho^2 V>0$ uniformly, so the new solution has $\widetilde F=1+O(\rho^2)$ at zero and remains untrapped. Beyond the ball, the original $\widetilde w\widetilde Y$ has positive infimum by Eq.~\eqref{sm:eq:transportdiff} and its growth at infinity. The charge difference is controlled by the same constant because the smoothed data have identical scalar tails. Thus the smoothed masses converge to a mass $\widetilde M\ge\mreg$.

At infinity $w=1+O(r^{-2})$, $\mathcal J=1+O(r^{-5})$ and $\rho^3=r^3-b^2/x+O(r^{-2})$. The shift $\rho-r=O(r^{-2})$ preserves both scalar coefficients. By Eq.~\eqref{sm:eq:charge} the left side of Eq.~\eqref{sm:eq:transportdiff} tends to $M-\widetilde M-b^2/x$. In particular the subtraction of the linearly divergent terms leaves the finite scalar charge unchanged.

\paragraph{The mass difference.}
For every exterior in Sec.~\ref{sm:sec:data} with $b>0$, if $\mreg$ is finite then
\[
  M-\mreg\ge
  \begin{cases}
   2b^2,&0<b\le1,\\
   b+b^3,&b\ge1 .
  \end{cases}
\]
To see this, define
\[
 y=\frac{M-\mreg}{b^2},\qquad
 d_0=\frac{1}{b^2}\left(\widetilde M-\mreg+\int_b^\infty wr^2\Xi\,\dd r\right),
 \qquad \dd\lambda=\tfrac43(z-\sigma)\,\dd A_w .
\]
Both $d_0$ and the measure $\dd\lambda$ are nonnegative. The identity
$\omega(u^{-2}-1)=-A_w(z)\,(z-\sigma)' +(z-\sigma)A_w'/3$
follows from the formula for $u'$. Using $z-\sigma=1$ at $z=1$ and $z-\sigma=O(z^{-2})$ at infinity, integration by parts gives
\begin{equation}\label{sm:eq:transport}
 y=x^{-1}+d_0+\int_1^\infty \omega(u^{-2}-1)\,\dd z
   =x+x^{-1}+d_0+\int_1^\infty \dd\lambda .
\end{equation}
Hence $y\ge2$. For $b\ge1$ the restriction $x\le1/b$ improves this to $y\ge b+1/b$. Equality in either bound forces $\dd A_w=0$, hence $w=1$ and $\phi=0$ by the boundary falloff. It also requires $\Xi=0$ and $\mreg=0$. With constant scalar the transported center is empty AdS. The exterior is then vacuum with $M=m(b)=b+b^3$. Equality in $y\ge2$ further requires $b=1$. Thus $y>2$ for every exterior with $0<b<1$. To infer strictness for the infimum we will use attainment in Sec.~\ref{sm:sec:optimal}.

\paragraph{Equilibrium at a prescribed bath temperature.}
When $\mreg=0$, empty AdS and the Schwarzschild--AdS family suffice to compute the global minimum. For $t\ge0$,
\begin{equation}\label{sm:eq:equilibrium}
 \min\Phi_t=
 \begin{cases}
 0,&0\le t\le4,\\[2pt]
 B(1-B^2)/2,&t>4,\qquad B=(t+\sqrt{t^2-12})/6 .
 \end{cases}
\end{equation}
For $t<4$ every exterior has $\Phi_t\ge(4-t)b^2/2>0$. At $t=4$ the only black hole with $\Phi_t=0$ is the vacuum hole at $b=1$. For $t>4$ each exterior with $0<b<1$ has $\Phi_t>(4-t)/2$, the value for the vacuum hole at $b=1$. It remains to minimize $m(b)-tb^2/2$ on $b\ge1$, where vacuum data attain the mass bound at each radius. Its derivative $1+3b^2-tb$ changes sign once, at $B>1$. The minimizing black hole is unique up to slicing and has negative free energy. The general hypothesis permits other zero-energy centers. In the quadratic Robin model, Eq.~\eqref{sm:eq:square} excludes them.

\section{The linear response and the positive-energy range}\label{sm:sec:linear}

From now on $V=-3-\phi^2$ and $\Wb(a)=\kappa a^2/2$. One linear problem tests center positivity at $b=0$ and vacuum optimality at $b>0$. Set $m(b)=b+b^3$, $F_b=1+r^2-m(b)/r$ and $L_b=r^2F_b$. Normalize the regular solution by
\begin{equation}\label{sm:eq:mode}
 (L_bu_b')'=-2r^2u_b,\qquad
 u_b=r^{-1}+\kappa_b r^{-2}+O(r^{-3}).
\end{equation}
For $b=0$ it is $u_0=2\arctan(r)/(\pi r)$, with $\ko=-2/\pi$.

The theory fixes $\kappa$. The geometry fixes $\kappa_b$, independently of $\kappa$. The regular mode obeys the Robin condition when the two coincide. For the connection to stability see Refs.~\cite{hw,ficek}.

\paragraph{Existence and normalization.} For $b>0$, regularity fixes $L_bu_b'=0$ at $b$. Start with a positive horizon value. Integrating $-2s^2u_b(s)$ from $b$ to $r$ gives the numerator of $u_b'$. The interval length cancels the simple zero of $L_b$ in the denominator. A second integration gives a contraction on a short interval of continuous functions. Rescaling the interval gives smooth dependence on $b>0$.

With $y=ru_b$ we have $(F_by')'=m(b)y/r^3$, so $y$ stays positive and increases. The bound
\[
 (\log y)'\le\frac{m(b)(b^{-2}-r^{-2})}{2F_b}
\]
is integrable from the horizon to infinity. Thus $y$ has a finite positive limit, which we set to one. The equation for $y$ is regular at $1/r=0$, giving the expansion in \eqref{sm:eq:mode} and $-\kappa_b=m(b)\int_b^\infty y\,\dd r/r^3>0$. Both coefficients vary smoothly with $b>0$. Integrating \eqref{sm:eq:mode} shows $u_b'<0$. Using $y(s)\le y(r)$ for $s\le r$ gives
\begin{equation}\label{sm:eq:linear-gradient}
 0<-\frac{r u_b'}{u_b}\le
 \frac{r(r+b)}{1+r^2+rb+b^2}<1,\qquad
 |u_b'|\le\frac{r^2-b^2}{L_b}\le\frac{2}{1+r^2}.
\end{equation}

\paragraph{A nonlinear mass inequality.}
Use the logarithmic derivative of $u_b$ to control any amplitude. Set $j_b=L_bu_b'/u_b$ and $D_2=\mu-m(b)-j_b\phi^2/2$.
Since $j_b'=-2r^2-j_b^2/L_b$, the constraint gives the exact identity
\begin{equation}\label{sm:eq:square}
 D_2'+\frac{h}{r}D_2
 =\frac{L_b}{2}\left(\phi'-\frac{u_b'}{u_b}\phi\right)^2
 -\frac{rj_b}{4}\phi^2\phi'^2+r^2\Xi\ge0 .
\end{equation}
The second term is nonnegative because $j_b<0$ outside the inner endpoint. At either a regular center or a marginal sphere $D_2=0$. At infinity $j_b=-r^3-\kappa_b r^2+O(r)$, so $D_2(\infty)=M-m(b)-(\kappa-\kappa_b)a^2/2$. Multiplying by $w$ and integrating gives
\begin{equation}\label{sm:eq:linear-mass}
 M\ge m(b)+\tfrac12(\kappa-\kappa_b)a^2 .
\end{equation}
Equality requires $\phi=0$ and $\Xi=0$, since even a nonzero multiple of $u_b$ makes the second term on the right of \eqref{sm:eq:square} positive. In particular $\mreg=0$ for $\kappa\ge\ko$, as attained by empty AdS.

\paragraph{Sharpness at a regular center.} If $\kappa<\ko$, choose time-symmetric data $\phi=a u_0+(\kappa-\ko)a\,\chi(r/R)/r^2$ with a smooth cutoff rising from zero to one on $1<r/R<2$. The mismatch inside the first square is $O(|a|/r^3)$ for $r\ge R$ and zero elsewhere. The two scalar terms in \eqref{sm:eq:square} therefore contribute $O(a^2/R+a^4)$ to the integrated identity. The mass is negative for sufficiently large $R$ followed by sufficiently small nonzero $a$. The center is regular and $F>0$ by $(wY)'=w(1-r^2V)>0$.

\paragraph{An analytic lower bound on $\kappa_b$.}
For a regular trial function $f=1/r+\zeta/r^2+O(r^{-3})$ with differentiated falloff, integration by parts gives
\[
 \int_b^\infty L_b(f'-u_b'f/u_b)^2\,\dd r
 =\lim_{R\to\infty}\left[
 \int_b^R(L_b f'^2-2r^2f^2)\,\dd r+R+2\zeta+\kappa_b\right].
\]
The lower boundary term vanishes. For $f=u_0$ the center square vanishes identically. Subtracting the center identity and using $L_0-L_b=m(b)r$ gives
\begin{align}
 \kappa_b-\ko
 &\ge \int_0^b(L_0u_0'^2-2r^2u_0^2)\,\dd r
          +m(b)\int_b^\infty r u_0'^2\,\dd r \nonumber\\
 &\ge -\frac{8b^3}{3\pi^2}
       +m(b)\left(\frac12-\frac4{\pi^2}-\frac{4b^4}{9\pi^2}\right).
 \label{sm:eq:trial}
\end{align}
Here $u_0\le 2/\pi$ and $|u_0'|\le4r/(3\pi)$ follow from \eqref{sm:eq:mode}. Integrating $(\arctan r-r/(1+r^2))^2/r^3$ by parts and setting $r=\tan\theta$ gives $\int_0^\infty r u_0'^2\,\dd r=1/2-4/\pi^2$. Section~\ref{sm:sec:example} uses concavity to apply the bound on an entire interval.

\section{An ordered family of static comparison solutions}\label{sm:sec:scalar}

Fix $b>0$ and vary $c=\phi(b)$ without imposing $\beta=\kappa a$. We show that the static profiles never cross and cover every local field value and every boundary amplitude $a$. Section~\ref{sm:sec:optimal} uses this family to bound the mass of any exterior and recovers the Robin condition at the minimum.

\paragraph{Regularity and continuation.}
Recall that a dot denotes $\dd/\dd\log r$. Write $H=F/r^2$, $D=3+r^{-2}+\phi^2$, $p=\dot\phi$. For the metric in Sec.~\ref{sm:sec:data}, subtracting the radial and temporal Einstein equations gives $w'/w=r\phi'^2/2$. The angular equation follows from the contracted Bianchi identity for $r>b$ and regularity at the horizon. The radial constraint and $(wr^2F\phi')'=-2wr^2\phi$ close the system,
\begin{equation}\label{sm:eq:static}
 \dot w=wh,\qquad \dot H=D-(3+h)H,\qquad H\dot p=-2\phi-Dp,
 \qquad h=p^2/2 .
\end{equation}
At $b$ we have $H=0$ and $p=-2c/D(b)$. The regular branch obeys
\[
 wY=\int_b^r w(s)s^2D(s)\,\dd s,\qquad
 p=-\frac{2\int_b^r w(s)s^2\phi(s)\,\dd s}{\int_b^r w(s)s^2D(s)\,\dd s}.
\]
For local existence, set $w(b)=1$ temporarily. Given $p$, integrate $\dot\phi=p$ and $\dot w=wh$ and form the quotient on the right. After cancellation of $r-b$ the denominator is bounded away from zero. On a bounded ball about $p(b)$ the map has Lipschitz constant $O(\delta)$ on an interval of length $\delta$, since the inputs enter through integrals. Every smooth solution obeys this integral equation because $wYp$ vanishes at $b$. The map preserves a closed ball for sufficiently small $\delta$, giving a unique solution there. In particular $F'(b)=[1-b^2V(c)]/b>0$ excludes an additional degenerate regular branch. The same contraction on a complex disk in $r-b$ for nearby $(b,c)$ gives analytic dependence and a regular continuation across the horizon.

\paragraph{Why the scalar has no nodes.} Take $c>0$. While $\phi>0$, the integral formulas imply $H>0$ and $p<0$ outside the horizon. Write $K=-p/\phi$. Since $K(b)=2/D(b)<1$, the product $r\phi$ initially increases. Up to a first contact with $K=1$, we have $s\phi(s)\le r\phi(r)$ for $b\le s\le r$. Hence
\[
 K(r)\le r\frac{\int_b^r 2s w(s)\,\dd s}{\int_b^r (1+3s^2)w(s)\,\dd s}<1,
 \qquad
 D(r)K(r)\le r\frac{\int_b^r 2s w(s)\,\dd s}{\int_b^r s^2w(s)\,\dd s}\le3 .
\]
The second estimate uses $D(s)\ge D(r)$. To verify both, write $w(s)=w(b)+\int_b^s\dd w(v)$ with $\dd w\ge0$. The ratios are weighted averages of $r(r+v)/(1+r^2+rv+v^2)$ and $3r(r+v)/(r^2+rv+v^2)$, respectively. The first ratio is strictly below one, so contact is impossible. Therefore $\phi(r)\ge bc/r$ and no zero can occur.

All variables stay bounded on finite intervals, with $H$ bounded away from zero off the horizon. Also $\int_b^\infty p^2\,\dd\log r\le c^2/2$ since $p^2\le-\phi p$. Thus we can rescale $w$ to $w(\infty)=1$. A positive limiting $\phi$ would force $p$ to approach a strictly negative constant by the quotient. Consequently $\phi,p\to0$ and \eqref{sm:eq:static} gives $H\to1$.

\paragraph{The boundary expansion.}
The limiting scalar system has decay rates $1,2$ in $\log r$. Indeed with $s=\log r$, the limiting matrix for $(\phi,p)$ is $\left(\begin{smallmatrix}0&1\\-2&-3\end{smallmatrix}\right)$. The difference from this system is a matrix tending to zero times the same vector. Starting where its norm in the eigenbasis is below $\epsilon$, variation of constants and Gronwall's inequality give $(\phi,p)=O(r^{-1+\epsilon})$ for arbitrarily small $\epsilon>0$. Then $H-1=O(r^{-2+2\epsilon})$, so the forcing of the linear scalar system is $O(r^{-3+3\epsilon})$. Taking $\epsilon<1/3$ makes this forcing integrable even after multiplication by $r^2$ in logarithmic time. The two rescaled eigencomponents therefore have finite limits. Repeating the estimate with $\phi,p=O(1/r)$ yields
\[
 \phi=a/r+\beta_s/r^2+O(r^{-3}),\qquad
 \mu=-a^2r/2+\mu_{0,s}+O(r^{-1}).
\]
The $1/r$ terms cancel in $\mu'=hF-r^2\phi^2$. To justify parameter derivatives, make infinity a regular endpoint. Put $x=1/r$, $U=r\phi$, $D_m=-\mu-r^3\phi^2/2$ and $C=1+U^2/2+xD_m$. Then $H=1+x^2 C$ and $D_m(0)=-\mu_{0,s}-a\beta_s$ in the $x$ coordinate. Equation~\eqref{sm:eq:static} becomes
\begin{equation}\label{sm:eq:compactstatic}
 \begin{aligned}
 H U_{xx}&=(U^2/2-xD_m)U-(2+U^2/2+3xD_m)xU_x,\\
 (D_m)_x&=\tfrac12[U_x^2+C(U+xU_x)^2],\qquad
 (\log w)_x=-x(U+xU_x)^2/2 .
 \end{aligned}
\end{equation}
The expansions give finite limits of $U,U_x,D_m$ and $w$ for each solution. Choose $x_0>0$ small enough that $H>1/2$ on $[0,x_0]$. The data at $x_0$ depend smoothly on nearby $(b,c)$ by evolution from the regular horizon with $w(b)=1$. The chosen solution stays in a compact subset of the regular domain, so smooth dependence extends through $x=0$. Dividing by the positive smooth limit of $w$ restores the normalization. The differentiated expansions are thus locally uniform even at $c=0$.

\paragraph{Changing the horizon value.}
For variations at fixed coordinate $r$, define $\eta=\delta Y+Yp\,\delta\phi$. The linearized constraint gives $(\partial_{\log r}+h)\delta Y=2r^3\phi\,\delta\phi-Yp\,\delta p$. The scalar equation gives $(\partial_{\log r}+h)(Yp)=-2r^3\phi$. Adding the two contributions to $(\partial_{\log r}+h)\eta$ yields $(w\eta)'=0$. At fixed $b$ we have $\eta(b)=0$, hence $\delta H=-Hp\,\delta\phi$. Substituting this in the linearized scalar equation for $\xi=\partial_c\phi$ gives
\[
 H\ddot\xi+D\dot\xi+(2+4\phi p+Dp^2)\xi=0 .
\]
Eliminating the second derivatives yields
\begin{equation}\label{sm:eq:wronskian}
 \partial_{\log r}\!\left[wY(\phi\dot\xi-p\xi)\right]
   =wr^3\xi\phi^3K(4-DK).
\end{equation}
The bracket vanishes at the horizon. Its derivative has the sign of $\xi$ because $4-DK\ge1$. Now $\phi\dot\xi-p\xi=\phi^2\partial_{\log r}(\xi/\phi)$. Thus $\xi/\phi$ increases from $1/c$ as long as $\xi>0$, ruling out a first zero. We obtain $a_c=\partial_c a\ge a/c$ and
\[
 \lim_{r\to\infty}wY(\phi\dot\xi-p\xi)
  =\beta_s a_c-a\,\partial_c\beta_s>0 .
\]
The limit is strictly positive since the bracket increases throughout the exterior. For $R_b(a)=\beta_s(b,a)/a$ this gives
\[
 \partial_a R_b=-\frac{\beta_s a_c-a\,\partial_c\beta_s}{a^2 a_c}<0 \qquad (c>0).
\]
Since $a\ge bc$, the map $c\mapsto a$ is strictly increasing and onto the real line by reflection. The same holds for $c\mapsto\phi(r)$ at each finite $r\ge b$, since $\phi(r)\ge bc/r$ for $c>0$. At $c=0$ we have $\partial_c\phi=u_b/u_b(b)$, so $a_c$ is positive there too. Thus $R_b$ extends smoothly and evenly to $R_b(0)=\kappa_b$ and decreases strictly for $a>0$.

\section{Global minimization and equality at fixed mass}\label{sm:sec:optimal}

\paragraph{Varying the horizon radius and the scalar amplitude.}
Write $I(b,a)=\mu_{0,s}+a\beta_s$ and evaluate $w\eta$ from Sec.~\ref{sm:sec:scalar} at both ends. Varying $Y(b)=0$ gives $\eta(b)=-[1-b^2V(c)]\delta b$. At infinity the terms $\pm ra\,\delta a$ in $\delta Y$ and $Yp\,\delta\phi$ cancel, leaving $\eta=-\delta I-\beta_s\delta a+o(1)$. Thus
\begin{equation}\label{sm:eq:firstlaw}
 I(b,0)=m(b),\qquad I_a=-\beta_s,\qquad
 I_b=w(b)[1-b^2V(c)]=b\,t_H>0 .
\end{equation}

\paragraph{Comparison with an arbitrary exterior.}
Fix $b$. At every $r$ let $\widehat Y(r,z)$ and $p_*(r,z)$ be the values of $Y,p$ on the unique static solution with $\phi(r)=z$. The fixed-$b$ variation gives $\partial_z\widehat Y=-\widehat Yp_*$. For a trial profile define $\Delta Y=\widehat Y(r,\phi(r))-Y(r)$. Matching the local field cancels the potential. The constraint and chain rule give
\begin{equation}\label{sm:eq:comparison}
 (\partial_{\log r}+h)\Delta Y
  =\tfrac12\widehat Y(p-p_*)^2+r^3\Xi\ge0,\qquad \Delta Y(b)=0 .
\end{equation}
Here $h,w$ belong to the trial data. The static profile chosen at $r$ can change as $r$ varies. This adds $-\widehat Yp_*(p-p_*)$ to the static derivative of $\widehat Y$. Combining this term with $\widehat Y(p^2-p_*^2)/2$ gives the square in Eq.~\eqref{sm:eq:comparison}. Multiplication by $w$ and integration outwards give $\Delta Y\ge0$.

\paragraph{The finite term at infinity.} Let $a_r$ be the asymptotic amplitude of the static solution chosen at $r$. For every fixed $\epsilon>0$, solutions with amplitudes $a\pm\epsilon$ bracket the trial field at sufficiently large $r$. Thus $a_r\to a$. The locally uniform expansion in Sec.~\ref{sm:sec:scalar} gives $a_r-a=(\beta-\beta_s(b,a))/r+o(r^{-1})$. Although this shift vanishes, it multiplies a term that grows linearly with radius,
\[
 \widehat Y-Y=\tfrac12r(a_r^2-a^2)+\mu_0-\mu_{0,s}(b,a_r)+o(1).
\]
The first term tends to $a(\beta-\beta_s)$. Keeping it combines the metric and scalar contributions into the same energy as in Eq.~\eqref{sm:eq:charge},
\[
 0\le\Delta Y(\infty)=\mu_0+a\beta-I(b,a),
 \qquad M\ge I(b,a)+\Wb(a).
\]
The first relation holds for any subleading coefficient $\beta$. The auxiliary solution at $(b,a)$ saturates the bound on $\mu_0+a\beta$. To attain the mass bound it must also satisfy $\beta=\kappa a$.

If $\Delta Y(\infty)=0$, integration forces $\Xi=0$ and $p=p_*$. To see why this selects a single solution, write $\phi(r)=\phi_s(r;c(r))$. Then $p-p_*=r(\partial_c\phi_s)c'(r)$. Since $\partial_c\phi_s>0$, the parameter $c$ is constant throughout the connected exterior. We verify the embedding below.

\paragraph{Existence of a minimum.}
For negative $\kappa$ we must exclude escape to $|a|=\infty$. Set $z=|\phi|$, $Z=1+z^2/2-z^3/[100(1+z)]$ and $D_Z=\mu+r^3(Z-1)$. Direct expansion gives
\[
 2Z(3Z+V)-Z_\phi^2
 =\frac{z^4(4791+19188z+28602z^2+18812z^3+4606z^4)}
 {10^4(1+z)^4}\ge0 .
\]
Thus $P_Z=\sqrt Z$ is a global $C^2$ weak fake superpotential in the terminology of Ref.~\cite{en}, with $V\ge2(P_Z')^2-3P_Z^2$ and $P_Z=1+\phi^2/4-|\phi|^3/200+O(\phi^4)$. We use it only to control large amplitudes. Center positivity already follows from Eq.~\eqref{sm:eq:square}. Completing the square in $p$ gives
\[
 \dot D_Z+hD_Z=r^3(3Z+V+Z_\phi p+hZ+\Xi)+rh\ge0 .
\]
The initial value is $b+b^3Z(|c|)$ on the static branch and is nonnegative for all admissible exteriors. Since $D_Z(\infty)=\mu_0+a\beta-|a|^3/100$, integration with $w$ gives $\mu_0+a\beta\ge |a|^3/100$. In particular $I(b,a)\ge|a|^3/100$, so $I(b,a)+\kappa a^2/2$ attains its minimum.

\paragraph{Which minimum is physical?} By Eq.~\eqref{sm:eq:firstlaw} the derivative with respect to $a$ is $\kappa a-\beta_s=a[\kappa-R_b(a)]$. For $\kappa\ge\kappa_b$ it is strictly positive at every $a>0$, even at threshold. Otherwise the potential decreases immediately to the right of zero. The cubic bound ensures a positive minimizer, and strict decrease of $R_b$ allows only one positive critical point. Reflection gives its only partner. In either case stationarity enforces the Robin condition, and the static solution saturates Eq.~\eqref{sm:eq:comparison}. Thus
\begin{equation}\label{sm:eq:minimum}
 \begin{aligned}
 \Ec_\kappa(b)&=\min_{a\in\mathbb R}\left[I(b,a)+\frac{\kappa a^2}{2}\right],\\
 a_*(b)&=
 \begin{cases}
 0 & \kappa\ge\kappa_b,\\
 \text{the unique positive root of }R_b(a)=\kappa & \kappa<\kappa_b .
 \end{cases}
 \end{aligned}
\end{equation}
Here $a_*$ denotes the nonnegative choice. When $a_*>0$, the vacuum still solves the same Robin problem but has higher mass at the same radius. Uniqueness refers to the positive hairy solution at given $(b,\kappa)$ and to the minimizing exterior up to the stated symmetries.

\paragraph{Inverting the minimum mass.} The cubic bound is uniform on compact intervals of $b$. Thus any sequence of minimizers at radii approaching $b$ stays bounded, and every limit point minimizes at $b$. Uniqueness for $a\ge0$ gives continuity of $a_*$ and of the minimum. For $b'>b$ put $a'=a_*(b')$, $a=a_*(b)$. Using each amplitude as a trial at the other radius gives
\[
 0<I(b',a')-I(b,a')\ \le\ \E(b')-\E(b)\
 \le\ I(b',a)-I(b,a).
\]
The strict inequality follows from Eq.~\eqref{sm:eq:firstlaw}. Dividing by $b'-b$ and letting the radii approach one another from either side gives
\begin{equation}\label{sm:eq:derivative}
 \E'(b)=I_b(b,a_*(b))=b\,t_H>0 .
\end{equation}
This argument needs no derivative of $a_*$ at a bifurcation.

For $\kappa\ge\ko$, \eqref{sm:eq:transport} and the vacuum trial give $2b^2\le\E(b)\le m(b)$, with $\E(b)=m(b)$ for $b\ge1$. Hence $\E$ extends continuously to $\E(0)=0$ and ranges over $[0,\infty)$. A marginal sphere of mass $M$ satisfies $b\le\E^{-1}(M)$, with equality realized by the minimizing black hole.

\paragraph{A test using only the vacuum geometry.}
Let $M>0$ and let $m(b_{\rm v})=M$. Strict increase of $\E$ and the characterization of its minimizer give
\[
 \E^{-1}(M)>b_{\rm v}
 \quad\Longleftrightarrow\quad
 \E(b_{\rm v})<m(b_{\rm v})
 \quad\Longleftrightarrow\quad
 \kappa<\kappa_{b_{\rm v}} .
\]
If the inequality holds, the maximizer has hair because no larger vacuum hole has mass $M$. Otherwise the vacuum attains the maximum, including at threshold. The monotonicity used here is that of $\E$ in $b$. The response $\kappa_b$ need not be monotone.

\paragraph{Rigidity under a change of radial slice.}
Equality in the area bound at fixed positive $M$ requires equality in both the profile and amplitude comparisons. The scalar sign is the only possible degeneracy of the amplitude. Let $F,w$ be the matched static quantities. On $r>b$ a radial graph of Killing time $\tau$ with
\[
 \tau'=\frac{v}{wFP},\qquad
 \frac{1}{F}-w^2F\tau'^2=\frac{1}{P^2}
\]
has the given intrinsic metric and $nr=v$ in its future normal. Its scalar momentum is $v\phi'$, as required by $\Xi=0$. Indeed the future normal has components $(P/(wF),v)$ in $(\tau,r)$. Extending it by time translation gives $\nabla_\mu n^\mu=(wr^2v)'/(wr^2)$. Subtracting the two angular curvatures $v/r$ gives $v'+vw'/w=v'+r\pi_\phi\phi'/2$, precisely the required radial curvature.

In ingoing time $\tau_{\rm in}=\tau+\int\dd r/(wF)$ the slope is $1/[wP(P-v)]$, finite at a strict future crossing. For a regular throat $v(b)=0$ and $v=O(r-b)$ by smoothness. Since $F$ has a simple zero by \eqref{sm:eq:static}, $\tau'=O((r-b)^{-1/2})$ and the graph is smooth in $\sqrt{r-b}$ through its edge in regular bifurcation coordinates. Thus rigidity refers to the exterior up to slicing, with no assertion about the interior.

\paragraph{Attainment on a slice with one asymptotic end.}
The minimizing exterior can also be realized on a slice crossing a future horizon. Continue the static scalar just inside $b$ and join smoothly to a constant near the center. Take $\pi_\phi-v\phi'$ to be a bump supported in this constant region away from the origin. Without the bump, integrating \eqref{sm:eq:constraint} from zero gives $Y(b)>0$ since $V<0$. The bump decreases $w(b)Y(b)$ linearly in its squared amplitude, so we can set $Y(b)=0$. Uniqueness recovers the static $Y$ near $b$ and throughout the exterior.

Set $v=-kr$ inside, with $k>0$ sufficiently large to ensure $F+v^2>0$, and taper $v$ smoothly to zero outside $b$. Then $P=\sqrt{F+v^2}$, $\pi_\phi$ and the principal curvatures of Sec.~\ref{sm:sec:data} are regular and solve the constraints. This yields a smooth one-ended realization with an untrapped static exterior and the prescribed future marginal inner sphere.

\section{An analytic mass interval at fixed coupling}\label{sm:sec:example}
Fix $\kappa=-5/8$. Since $\pi<22/7$, $\kappa>\ko$. Equations~\eqref{sm:eq:linear-mass} and \eqref{sm:eq:equilibrium} then establish center positivity and the free energy at every temperature.

\paragraph{Strict gain at a prescribed mass.}
Adding $\ko$ to the last line of \eqref{sm:eq:trial} gives $\kappa_b\ge q(b)$ with
\begin{equation}\label{sm:eq:fixed}
 q(b)=-\frac2\pi+\left(\frac12-\frac4{\pi^2}\right)b
      +\left(\frac12-\frac{20}{3\pi^2}\right)b^3
      -\frac4{9\pi^2}(b^5+b^7).
\end{equation}
Every coefficient of degree three or higher is negative since $\pi^2<10$. Thus $q''(b)<0$ for $b>0$. Replacing $\pi$ by $333/106$ decreases $q$ and gives the rational bounds
\[
 q(1/6)>-\frac{622}{1000},\qquad q(3/5)>-\frac{623}{1000}.
\]
Both exceed $-5/8$, so $\kappa_b>\kappa$ on $[1/6,3/5]$ by concavity. Since $m(1/6)=37/216<1/5$ and $m(3/5)=102/125>4/5$, the vacuum radius lies in this range for every $M\in[1/5,4/5]$. Section~\ref{sm:sec:optimal} gives $S_{\max}(M)>S_{\rm vac}(M)$ throughout. The endpoints need not be transition masses.

\paragraph{The point shown in Fig.~1.}
We now fix the \emph{hairy} radius $b_0=1/3$ and find its mass. Here $\kappa_{1/3}\ge q(1/3)>-5/8$.

At $b_0$ the second derivative of $I(b_0,a)+\kappa a^2/2$ at $a=0$ is $\kappa-\kappa_{1/3}<0$. Equation~\eqref{sm:eq:minimum} shows that the nonzero minimum is attained in the Robin theory. Since $b_0<1$, the strict comparison in Sec.~\ref{sm:sec:transport} and the strict improvement on the vacuum trial give
\begin{equation}\label{sm:eq:masswindow}
 \frac29 < M_0:=\Ec_{-5/8}(1/3)<\frac{10}{27}.
\end{equation}
Thus $M_0$ lies in the interval just proved. Here $10/27$ is the vacuum mass at the \emph{same radius}. For the vacuum hole of the \emph{same mass}, solve $b_{\rm v}+b_{\rm v}^3=M_0$. Then $0<b_{\rm v}<1/3$, and
\[
 S_{\rm vac}(M_0)=\frac{\pi L^2}{G_N}b_{\rm v}^2
  <\frac{\pi L^2}{9G_N}=S_{\max}(M_0).
\]
Comparing the two static solutions proves the strict inequality. Identifying the right side with the maximum requires the bound on every profile in Eq.~\eqref{sm:eq:comparison} and attainment in Eq.~\eqref{sm:eq:minimum}.

\section{Numerical checks}\label{sm:sec:checks}
\paragraph{Radial shooting.} For Fig.~1 we solve Eq.~\eqref{sm:eq:compactstatic} in the coordinate $x=1/r$ on $0\le x\le1/b$. We integrate from the horizon to $x=0$ by fourth-order Runge--Kutta, starting with $w(b)=1$ before normalization and
\[
 U(1/b)=bc,\qquad U_x(1/b)=b^2c[2/D(b)-1].
\]
To obtain the horizon value of $U_{xx}$, differentiate the first equation in~\eqref{sm:eq:compactstatic} once, retaining the $U_{xx}$ term on the right. At $x=0$ read off $a=U$, $\beta_s=U_x$ and $I=-D_m$. The linearized equation gives $\kappa_b$ for Fig.~2. Where $\kappa_b>\kappa$, solve $\beta_s/a=\kappa$ for $c^2$, using the limiting value $\kappa_b$ of the ratio at $c=0$. Elsewhere use the vacuum solution.

\paragraph{An independent boundary value calculation.} We also use Chebyshev collocation with Newton iteration. We write the scalar equation as $(wHU_x)_x=w(U^2/2-xD_m)U$, impose $U_x=\kappa U$ at $x=0$ and enforce $H=0$ and the regular derivative at $1/b$. The table compares the two methods at $b=1/3$ and $\kappa=-5/8$. Its last column gives the percentage increase in area relative to the vacuum hole of the same mass, with $b_{\rm v}+b_{\rm v}^3=M_0$.
\begin{center}
\setlength{\tabcolsep}{9pt}\begin{tabular}{lccc}
\hline\hline
Method & $\kappa_{1/3}$ & $M_0$ & $100[(3b_{\rm v})^{-2}-1]$\\
\hline
Shooting, 256 steps & $-0.6076043228$ & $0.37002477685$ & $0.155728972$\\
Shooting, 2048 steps & $-0.6076043228$ & $0.37002477685$ & $0.155728972$\\
Collocation, degree 24 & $-0.6076043230$ & $0.37002477684$ & $0.155728975$\\
Collocation, degree 48 & $-0.6076043228$ & $0.37002477685$ & $0.155728972$\\
\hline\hline
\end{tabular}
\end{center}
The hairy solution has $t_H\simeq3.99350$. The bath in Fig.~1(a) has $t=4$. The table quantifies the gain proved in Sec.~\ref{sm:sec:example}.

As a normalization check put $J=r^2w(F'/2+Fw'/w-F/r)$. Equation~\eqref{sm:eq:static} gives $J'=-w$. Using $J(b)=b^2t_H/2$ and $J+r\to(3I+a\beta_s)/2$ gives
\[
 3I+a\beta_s-b^2t_H-2b-2\int_b^\infty(1-w)\,\dd r=0.
\]


\begin{thebibliography}{99}
\bibitem{penrose} R. Penrose, Naked singularities, Ann. N.Y. Acad. Sci. \textbf{224}, 125 (1973).
\bibitem{hpen} N. Engelhardt and G.~T. Horowitz, Holographic argument for the Penrose inequality in AdS spacetimes, Phys. Rev. D \textbf{99}, 126009 (2019).
\bibitem{folkprl} {\AA}. Folkestad, Penrose inequality as a constraint on the low energy limit of quantum gravity, Phys. Rev. Lett. \textbf{130}, 121501 (2023).
\bibitem{folk} {\AA}. Folkestad, Holographic time crystals vs. Penrose, J. High Energy Phys. \textbf{03} (2026) 203.
\bibitem{en} N. Engelhardt and R. Nally, Cosmic censorship in the landscape of SUSY-broken AdS vacua, arXiv:2611.21722 [hep-th], Sec.~3.5, Eqs.~(3.123)--(3.125).
\bibitem{hp} S.~W. Hawking and D.~N. Page, Thermodynamics of black holes in anti-de Sitter space, Commun. Math. Phys. \textbf{87}, 577 (1983).
\bibitem{witten} E. Witten, Anti-de Sitter space, thermal phase transition, and confinement in gauge theories, Adv. Theor. Math. Phys. \textbf{2}, 505 (1998).
\bibitem{sm} See Supplemental Material at [URL will be inserted by publisher] for the initial data, proofs, fixed-mass test, numerical checks, code and figure data.
\bibitem{am} A.~J. Amsel and D. Marolf, Energy bounds in designer gravity, Phys. Rev. D \textbf{74}, 064006 (2006), Erratum, Phys. Rev. D \textbf{75}, 029901 (2007).
\bibitem{xy} Z.-Q. Xiao and R.-Q. Yang, Penrose inequality in holography, Phys. Rev. D \textbf{107}, 026013 (2023).
\bibitem{gpp} G.~W. Gibbons, M.~J. Perry, and C.~N. Pope, Bulk-boundary thermodynamic equivalence, and the Bekenstein and cosmic-censorship bounds for rotating charged AdS black holes, Phys. Rev. D \textbf{72}, 084028 (2005).
\bibitem{hm} T. Hertog and K. Maeda, Stability and thermodynamics of AdS black holes with scalar hair, Phys. Rev. D \textbf{71}, 024001 (2005).
\bibitem{bizon} P. Bizo\'n, D. Hunik-Kostyra, and M. Maliborski, AdS Robin solitons and their stability, Classical Quantum Gravity \textbf{37}, 105010 (2020).
\bibitem{hw} G.~H. Holzegel and C.~M. Warnick, Boundedness and growth for the massive wave equation on asymptotically anti-de Sitter black holes, J. Funct. Anal. \textbf{266}, 2436 (2014).
\bibitem{ficek} F. Ficek and M. Maliborski, Dynamics of nonlinear scalar field with Robin boundary condition on the Schwarz\-schild--anti--de~Sitter background, Phys. Rev. D \textbf{109}, 044015 (2024).
\bibitem{harada} T. Harada, T. Ishii, T. Katagiri, and N. Tanahashi, Hairy black holes in AdS with Robin boundary conditions, J. High Energy Phys. \textbf{06} (2023) 106, Figs.~2 and 7 and Appendix~C.
\bibitem{hh} T. Hertog and G.~T. Horowitz, Holographic description of AdS cosmologies, J. High Energy Phys. \textbf{04} (2005) 005, Sec.~4.3.
\bibitem{bat} L. Battarra, Spherical perturbations of hairy black holes in designer gravity theories, Classical Quantum Gravity \textbf{29}, 035011 (2012), Eq.~(9).
\bibitem{fhr} T. Faulkner, G.~T. Horowitz, and M.~M. Roberts, New stability results for Einstein scalar gravity, Classical Quantum Gravity \textbf{27}, 205007 (2010).
\end{thebibliography}
\end{document}